\documentclass[final,5p,times,twocolumn,]{elsarticle}

\usepackage{amssymb}
\usepackage{lipsum}
\usepackage{amsmath}
\usepackage{tikz}
\usepackage[compat=1.1.0]{tikz-feynman}
\usepackage{feynmf}
\usepackage{xcolor}
\usepackage{multirow}
\usepackage{soul}
\usepackage{physics}
\usepackage[numbers]{natbib}
\usepackage[utf8]{inputenc}
\usepackage{dcolumn}
\usepackage{bm}
\usepackage[pdftex,bookmarks,linktocpage,pdfpagelabels,plainpages=false,hyperfigures,linkcolor=cyan,citecolor=cyan, urlcolor=cyan]{hyperref}

\hypersetup{colorlinks=true}

\usepackage[left]{lineno}

\tikzfeynmanset{warn luatex=false}

\journal{Physics Letters B}

\begin{document}
\begin{frontmatter}



\title{Probing a TeV-scale scalar decaying to a light quark and dark matter in association with a bottom quark at the LHC}

\author[tamu]{Antimo Cagnotta}
\author[yonsei]{Ucheol Jeon}
\author[fdu]{Amandeep Kaur Kalsi}
\author[tamu]{Teruki Kamon}
\author[yonsei]{Seulgi Kim\corref{cor1}}\ead{seulgi.kim@cern.ch}
\cortext[cor1]{Corresponding author}
\author[yonsei]{Jason Sang Hun Lee}\ead{jason.lee@yonsei.ac.kr}
\author[vandy]{Denis Rathjens}
\author[nwu,uci]{Adrian Thompson}
\author[uos]{Ian James Watson}

\affiliation[tamu]{organization={Texas A\&M University},
            addressline={4242 TAMU},
            city={College Station},
            postcode={77843},
            state={Texas},
            country={U.S.A.}}
\affiliation[yonsei]{organization={Yonsei University},
            addressline={50 Yonsei-ro, Seodaemun-gu},
            city={Seoul},
            postcode={03722},
            country={Republic of Korea}}
            
\affiliation[fdu]{organization={Fairleigh Dickinson University Vancouver Campus},
            addressline={842 Cambie Street},
            city={Vancouver},
            postcode={V6B 2P6},
            state={British Columbia},
            country={Canada}}
\affiliation[vandy]{organization={Vanderbilt University},
            addressline={2301 Vanderbilt Place},
            city={Nashville},
            postcode={37235},
            state={Tennessee},
            country={U.S.A.}}

\affiliation[nwu]{organization={Northwestern University},
            addressline={633 Clark Street},
            city={Evanston},
            postcode={60208},
            state={Illinois},
            country={U.S.A.}}

\affiliation[uci]{organization={Department of Physics \& Astronomy, University of California},
            city={Irvine},
            postcode={92697},
            state={California},
            country={U.S.A.}}
            
\affiliation[uos]{organization={University of Seoul},
            addressline={163 Seoulsiripdae-ro, Dongdaemun-gu},
            city={Seoul},
            postcode={02504},
            country={Republic of Korea}}

\begin{abstract}
A minimal extension of the Standard Model that addresses both dark matter (DM) and the baryon asymmetry is investigated. The model introduces two TeV-scale color-triplet scalars. Each scalar couples to a pair of down-type quarks and to an up-type quark paired with a light Majorana fermion of $\mathcal{O}$(GeV) mass, which serves as a viable non-thermal DM candidate. We study production of the scalar through $db$ fusion and $sb$ fusion, followed by its decay to an up quark and the DM candidate. Since the initial-state $b$ quark arises from gluon splitting, the resulting monojet signature is accompanied by a $b$-tagged jet. We estimate the LHC sensitivity for integrated luminosities of $300~\mathrm{fb}^{-1}$ and $3000~\mathrm{fb}^{-1}$. The resulting exclusion contours in the coupling parameter space complement previous collider searches, neutron-antineutron oscillation searches, and binary-pulsar constraints.
\end{abstract}




\end{frontmatter}




\section{Introduction}
\label{sec:introduction}
In the Standard Model of particle physics (SM), the baryon number $B$ is conserved at the  perturbative renormalizable level as an accidental global symmetry of the Lagrangian. 
However, to account for the observed baryon asymmetry of the universe, $B$ has to be violated, which is one of the three Sakharov conditions~\cite{Sakharov:1967dj}.
Several scenarios beyond the SM such as the Minimal Supersymmetric Standard Model, and effective field theory approaches have been proposed to explain this asymmetry. 
Specifically, models involving baryon number violation through $\Delta B = 1$ and operators can arise from new physics at scales of $\cal{O}$(TeV), bringing them within the reach of laboratory experiments such as the LHC~\cite{Phillips:2014fgb}.
The parameter space of such models is also constrained by dinucleon decay processes as well as neutron star physics, neutron--antineutron ($n$--$\bar{n}$) oscillations, and other low-energy probes~\cite{Broussard:2025opd}.

A minimal extension of the SM has been proposed where $B$-violating interactions have been introduced via color-triplet scalars of $\mathcal{O}$(TeV) mass and a Majorana fermion that couples to right-handed quarks only~\cite{Allahverdi:2010im,Allahverdi:2013mza,Allahverdi:2017edd}. This extension is capable of explaining the coincidence in baryon and dark matter (DM) densities~\cite{Arkani-Hamed:2000ifx,Racker:2014yfa}. 
The model was examined by casting LHC results of monojet and dijet searches at 8 TeV~\cite{Dutta:2014kia}.
The present paper studies the collider phenomenology of such baryon-number-violating interactions at integrated luminosities of 300~fb$^{-1}$ and 3000~fb$^{-1}$, corresponding approximately to LHC Run 3 and expected High-Luminosity LHC (HL-LHC) datasets, respectively.

\section{The Model}
\label{sec:model}
\subsection{A Minimal Model}
The model considered in this paper is a minimal extension of the SM including a non-thermal DM candidate and two color-triplet charged scalars $X_{\alpha}$ ($\alpha$ = 1, 2) with masses in the $\mathcal{O}$(TeV) range. 
These scalars are color triplets under $\text{SU}(3)_c$ and singlets under $\text{SU}(2)_L$, carry hypercharge $+4/3$, and mediate baryon-number-violating interactions.
They are scalar diquarks that exhibit unique phenomenological consequences at colliders and other probes~\cite{Han:2009ya,Giudice:2011ak,Arnold:2012sd} that share gauge quantum numbers with scalar leptoquarks~\cite{Dorsner:2016wpm}. 
The model also includes a singlet Majorana fermion $\psi$, which is a stable DM candidate if the mass is similar to the proton~\cite{Allahverdi:2013mza,Allahverdi:2024ygd}. 
The addition of the $X_{\alpha}$ scalar allows for operators such as $X_\alpha \psi u^c_i$ and $X_\alpha^* d_i^{c}d_j^{c}$, which can support baryogenesis by interference of the tree-level and loop-level decays of $X_{\alpha}\to d_i d_j$, where $i$ and $j$ ($i \neq j)$ denote flavor indices of down-type quarks~\cite{Allahverdi:2010im,Allahverdi:2013mza,Allahverdi:2017edd}. The minimal interaction Lagrangian in the Weyl representation can be written as
\begin{equation}
    \label{eq:lag_int}
    \mathcal{L}_{\mathrm{int}} \supset \lambda_{\alpha i} X_\alpha u^c_i \psi  + \lambda_{\alpha i j}^\prime X_\alpha^* d_i^c d_j^c + \frac{m_\psi}{2}\bar{\psi}^c \psi + \text{h.c.}
\end{equation}
where h.c. denotes the Hermitian conjugate of the previous terms in the Lagrangian.
Hereafter, we write $X_\alpha \equiv X$ for simplicity and explicitly indicate $\alpha=1,2$ only when distinguishing $X_1$ from $X_2$ is necessary.
Searches for resonant production of $X$ have already been performed at the LHC. For example, the CMS Collaboration studied $\bar d_i \bar d_j \to X \to u\psi$ (or $c\psi$) using 13~TeV $pp$ collision data corresponding to 35.9~fb$^{-1}$~\cite{PhysRevD.97.092005}.
The absence of an observed excess motivates searches in complementary flavor structures and event topologies. 

\subsection{Monojet Signature}
\begin{figure}
\centering
    \begin{tikzpicture}
        \begin{feynman}
            \vertex (0);        
            \vertex (0a) [above right=1.7cm of 0];        
            \vertex (1) [below right=1.5cm of 0a] {$\bar{b}$};       
            \vertex (2) [above =1cm of 0a];       
            \vertex (2a) [above left =1.5cm of 2] {$d$};        
            \vertex (3) [right =2cm of 2];      
            \vertex (4) [above right =1.5cm of 3] {$\psi$}; 
            \vertex (5) [below right =1.5cm of 3] {$\bar{u}$};        
            \diagram* {
            (0) -- [gluon, edge label=\(g\)] (0a),
            (1) -- [fermion] (0a),
            (2) -- [anti fermion, edge label=\(b\)] (0a),
            (2a) -- [fermion] (2),
            (2) -- [scalar, edge label=\(X^{*}\)] (3),
            (4) -- [fermion] (3),
            (5) -- [fermion] (3)
            };
        \end{feynman}
    \end{tikzpicture}
\caption{Representative leading-order Feynman diagram for monojet signal processes with an additional $b$ quark from gluon splitting.
}
\label{fig:Feynman_diag}
\end{figure}
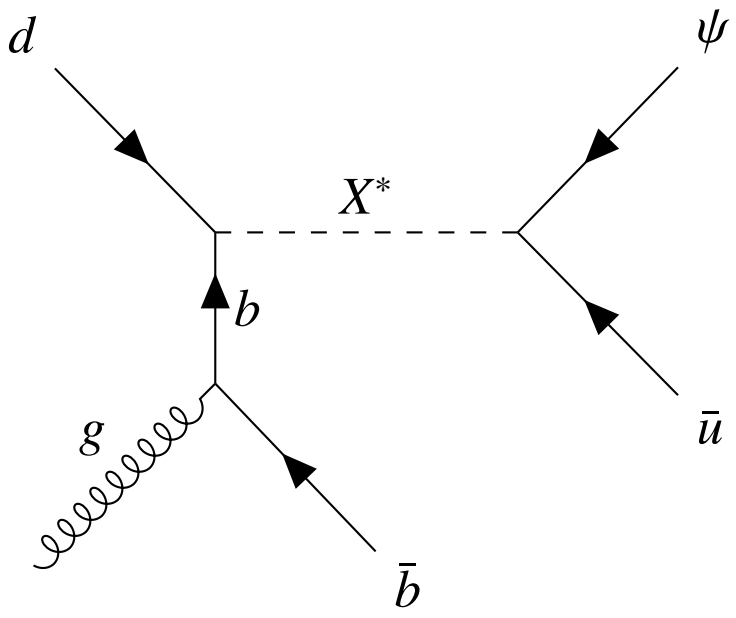

We consider a monojet topology in which $X$ decays to a $u$ quark and the DM candidate $\psi$, yielding a high-$p_T$ light-flavor jet and large missing transverse momentum. 
We set the coupling of $X$ to the charm quark to zero and consider only the $u\psi$ final state to focus on the experimentally simpler light-flavor monojet signature. 
$X$ can be produced through $ds$, $db$, and $sb$ fusion. However, the $ds$ coupling is strongly constrained by the Super-Kamiokande limits on dinucleon decay~\cite{Super-Kamiokande:2014hie, Takhistov:2016eqm}, whereas the third-generation couplings are much less constrained, since the corresponding nucleon processes are suppressed by loop and Cabibbo–Kobayashi–Maskawa (CKM) factors~\cite{Giudice:2011ak,Allahverdi:2024ygd}. We therefore set the $ds$ coupling to zero and retain only the $db$ and $sb$ couplings, unlike the CMS search in Ref.~\cite{PhysRevD.97.092005}, which also included the $ds$ coupling. Moreover, whereas that search vetoed events with $b$-tagged jets, we target the region removed by this veto by requiring an additional $b$ jet. This $b$ jet arises from gluon splitting, $g \to b\bar{b}$, where one $b$ quark enters the $db$ or $sb$ fusion, as illustrated in Fig.~\ref{fig:Feynman_diag}.
We assume $m_{X_1} \ll m_{X_2}$ to suppress production of $X_2$ and loop-induced interference effects.
While the CP asymmetry relevant for baryogenesis is maximized when $m_{X_1} \sim  m_{X_2}$, a baryon asymmetry can still be generated for $m_{X_1} \ll m_{X_2}$~\cite{Kalsi:2024hfe}.

The phenomenologically relevant part of the interaction Lagrangian is then
\begin{equation}
    \label{eq:lag_monojet}
    \mathcal{L}_{\textrm{monojet}} \supset \lambda_{\psi u} X \psi u^c + \lambda_{db} X^* d^c b^c + \lambda_{sb} X^* s^c b^c + \text{h.c.}
\end{equation}
The total cross section scales with the couplings as
\begin{equation}
\sigma \propto \frac { |\lambda_1|^{2}|\lambda_2|^{2}}{\Gamma_{X} } \, ,
\label{eqn:full_xsec_1}
\end{equation}
where, for convenience, we define $\lambda_1\equiv\lambda_{db}=\lambda_{sb}$ and $\lambda_{2}\equiv\lambda_{\psi u}$. 
The total width of $X$ is:
\begin{equation}
\begin{aligned}
    \Gamma_{X} \propto  \frac {1}{8 \pi m_X^2}  &  \Bigg[ 2|\lambda_1|^2 \sum_{i\neq j} | \vec{p}_{ij}| (m_{X}^{2} - m_{d_{i}}^2 - m_{d_{j}}^2)  \\ 
      & +  |\lambda_2|^2 \sum_{i} | \vec{p}_{i}| (m_X^2 - m_{u_{i}}^2- m_{\psi}^2) \Bigg] \, .
\end{aligned}
\label{eqn:full_xsec_2}
\end{equation}


In the limit where the quark and DM masses are negligible compared to $m_X$, the coupling dependence of the cross section reduces to
\begin{equation}
\sigma \propto \frac { |\lambda_1|^{2}|\lambda_2|^{2}}{ 4|\lambda_1|^{2} + |\lambda_2|^{2}} \, .
\label{eqn:xsec}
\end{equation}
This expression gives the scaling of the cross section with the two effective couplings $\lambda_1$ and $\lambda_2$.

\section{Simulation}
\label{sec:simulation}
Event generation was performed with \texttt{MadGraph5\_aMC@NLO (v2.6.7)} \cite{Alwall:2014hca} for proton-proton collisions at $\sqrt{s}=13$~TeV. Parton showering and hadronization were handled by \texttt{PYTHIA8 (v8.244)} \cite{SJOSTRAND2015159}, and detector simulation was carried out using \texttt{DELPHES (v3.4.2)} \cite{deFavereau:2013fsa} with a modified CMS-like detector configuration card. All signal and background samples were simulated at leading order (LO). Jet matching between the matrix element and parton shower is performed using the MLM matching scheme~\cite{Mangano:2006rw}.

For the signal simulation, the matrix element includes the hard process leading to a light-flavor jet from the $X$ decay and a bottom quark arising from gluon splitting or initial-state bottom contributions in the five-flavor scheme, together with up to two additional partons.

The values listed in Tab.~\ref{tab:xsec} are the production cross section times the branching ratio, $\sigma(pp\to X) \times \mathcal{B}(X\to u\psi)$, computed from full event simulation with \texttt{MadGraph5\_aMC@NLO} and \texttt{PYTHIA8} for $m_{X_1}=1$~TeV and $m_{X_2}=10$~TeV. 

For the monojet final state considered here, we consider the contributions from the following non-negligible backgrounds: $W (\rightarrow \ell\nu)$+jets, $Z (\rightarrow \nu \nu$)+jets, $t\bar{t}$, and diboson (VV) processes. 
The $W$+jets, $Z$+jets, and $t\bar{t}$ samples were generated with up to three additional partons in the matrix element. To improve the statistical precision in the high-$H_\mathrm{T}$ region, separate samples were produced in several exclusive $H_\mathrm{T}$ bins, where $H_\mathrm{T}$ denotes the scalar sum of the transverse momenta of all final-state partons. 
VV samples were generated according to their final states: $WW \rightarrow \ell\nu$, $WZ \rightarrow 2\ell$ and $WZ \rightarrow \ell\nu$ were produced with up to two additional partons in $H_{\textrm{T}}$ bins, while other processes such as $WW \rightarrow 2\ell + 2\nu$, $WZ \rightarrow 3\ell + \nu$ and $ZZ$ were generated without $H_{\textrm{T}}$ bins specified. 

Jets are clustered using the anti-$k_\mathrm{T}$ algorithm~\cite{Cacciari:2008gp} with a radius parameter of $R$ = 0.4. 
The default $b$-tagging efficiency parameterization in \texttt{DELPHES} was replaced with one corresponding to an algorithm used at CMS in Run 2, the CSVv2~\cite{CMS-PAS-BTV-15-001,BTV-16-002} with the medium working point, corresponding to a light-flavor misidentification probability of 1\%.





\begin{table}
    \centering
    \begin{tabular*}{\columnwidth}{@{\extracolsep{\fill}}ccccc@{}}
    \hline\hline
    \multicolumn{5}{c}{$\sigma_{pp \to X} \times \mathcal{B}_{X \to u\psi}$~[fb]} \\
    \hline
    & \multicolumn{4}{c}{$\lambda_2$} \\
    \hline
    $\lambda_1$ & 0.1 & 0.2 & 0.5 & 1.0 \\
    \hline
    0.1 & 11.69 & 28.22 & 46.46 & 51.00 \\
    0.2 & 12.83 & 43.22 & 130.9 & 182.5 \\
    0.5 & 13.04 & 50.91 & 268.3 & 683.9 \\
    1.0 & 14.24 & 56.88 & 340.6 & 1159 \\
    \hline\hline
    \end{tabular*}
    \caption{Production cross sections times the branching ratio for $X \to u\psi$, at $m_{X_1}=1$~TeV and $m_{X_2}=10$~TeV, with varying $\lambda_1$ and $\lambda_2$. The values follow the coupling dependence of Eq.~\ref{eqn:xsec}.}
    \label{tab:xsec}
\end{table}


\begin{figure}[hb!]
	\centering 
    \includegraphics[width=0.48\textwidth]{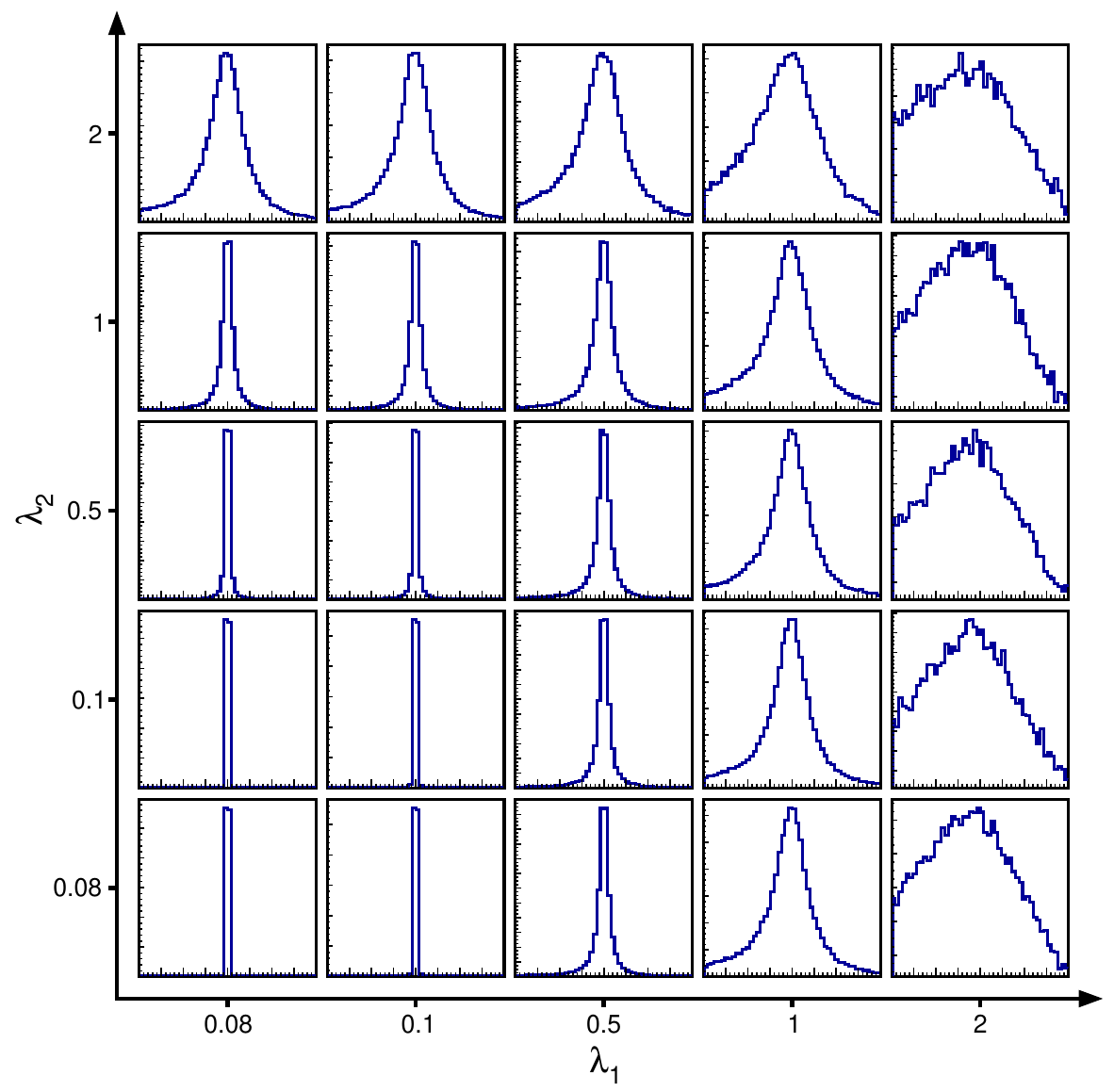}	
    \caption{
    Mass distribution at truth level for $X_1$ as a function of $(\lambda_1,\lambda_2)$ for $m_{X_1}$ = 1~TeV. The decay width is proportional to $4|\lambda_1|^2+|\lambda_2|^2$. The x-axis of each subplot is in the range of [800, 1200]~GeV. All the subplots are normalized to unit area.
    }
	\label{fig:mx1}%
\end{figure}

\section{Analysis}
\label{sec:analysis}
\subsection{Object and Event Selections}
The signal topology consists of one $b$-tagged jet, one light-flavor jet, and large missing transverse momentum arising from the DM candidate, $\psi$. 
Events are required to contain a $b$-tagged jet with $p_{\mathrm{T}} > 20$~GeV and $|\eta| < 2.4$, a light-flavor jet with $p_{\mathrm{T}} > 150$~GeV and $|\eta| < 2.4$, and missing transverse momentum $p_{\mathrm{T}}^{\mathrm{miss}} > 250$~GeV. 
The light-flavor jet must not be identified as either a $b$-tagged jet or a hadronically decaying $\tau$ candidate.
To suppress backgrounds with leptons in the final state, such as $W(\rightarrow \ell\nu)$+jets and $t\bar{t}$, 
events are vetoed if they contain any identified electron or muon with $p_{\mathrm{T}} > 10~\textrm{GeV}$, or any identified hadronically decaying $\tau$ with $p_{\mathrm{T}} > 20~\textrm{GeV}$, all within $|\eta| < 2.4$.
For electrons, muons, and hadronically decaying $\tau$ leptons, we adopt the default identification efficiency parameterizations provided in the CMS-like detector card of \texttt{DELPHES}. 

\begin{figure}
	\centering 
    \includegraphics[width=0.37\textwidth]{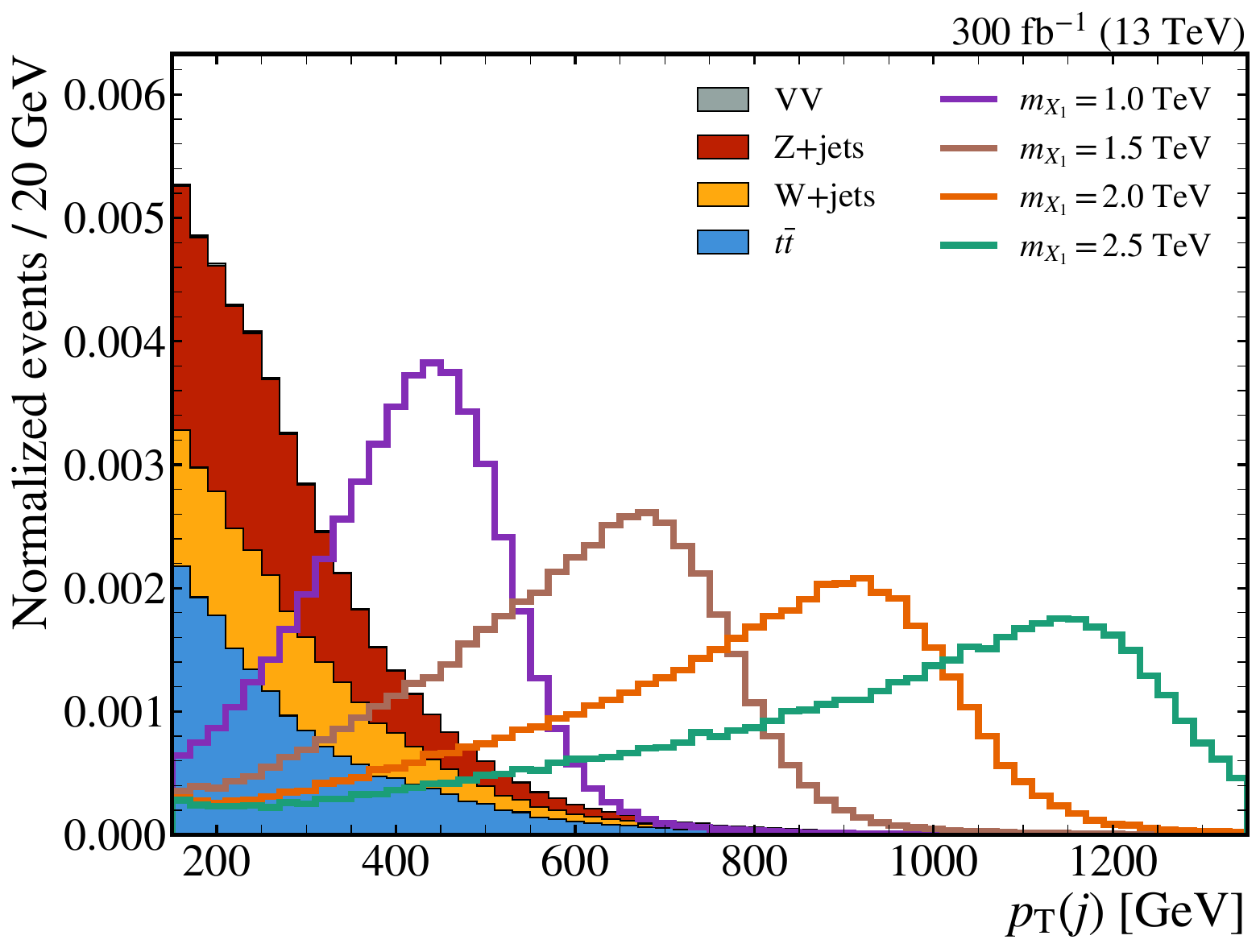}\\[3mm]
	\includegraphics[width=0.37\textwidth]{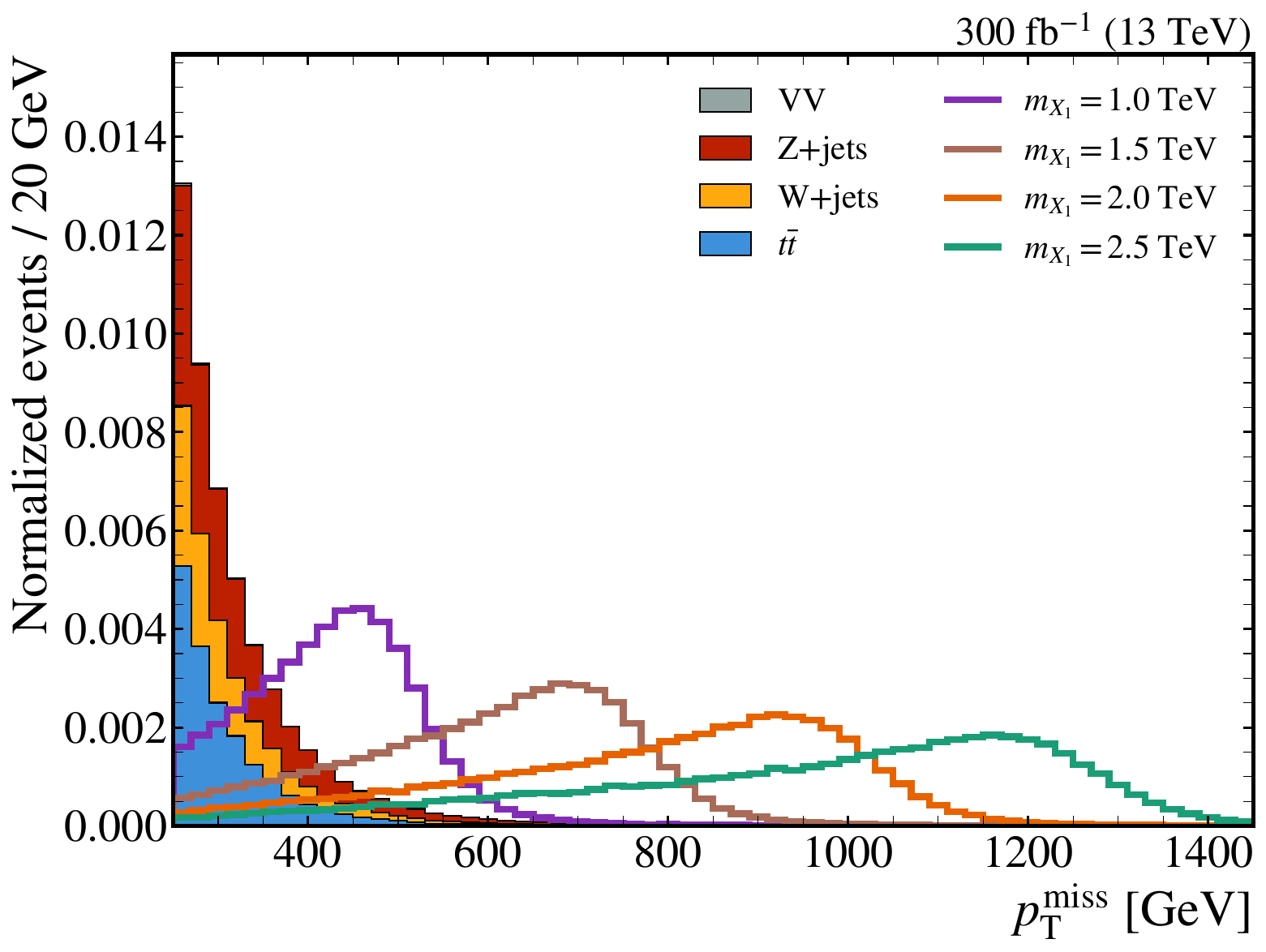}\\[3mm]		
	\includegraphics[width=0.37\textwidth]{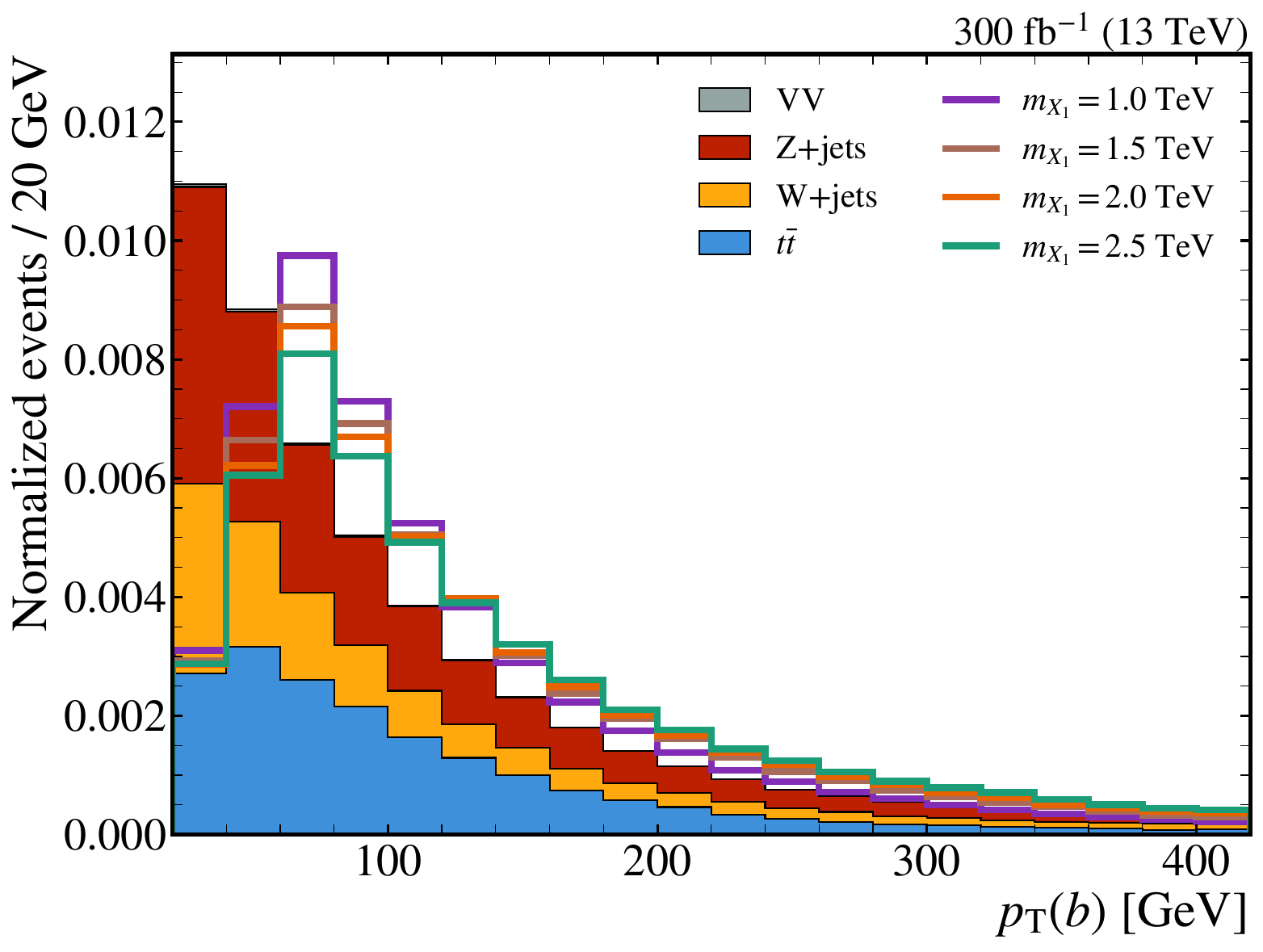}\\[3mm]		
    \includegraphics[width=0.37\textwidth]{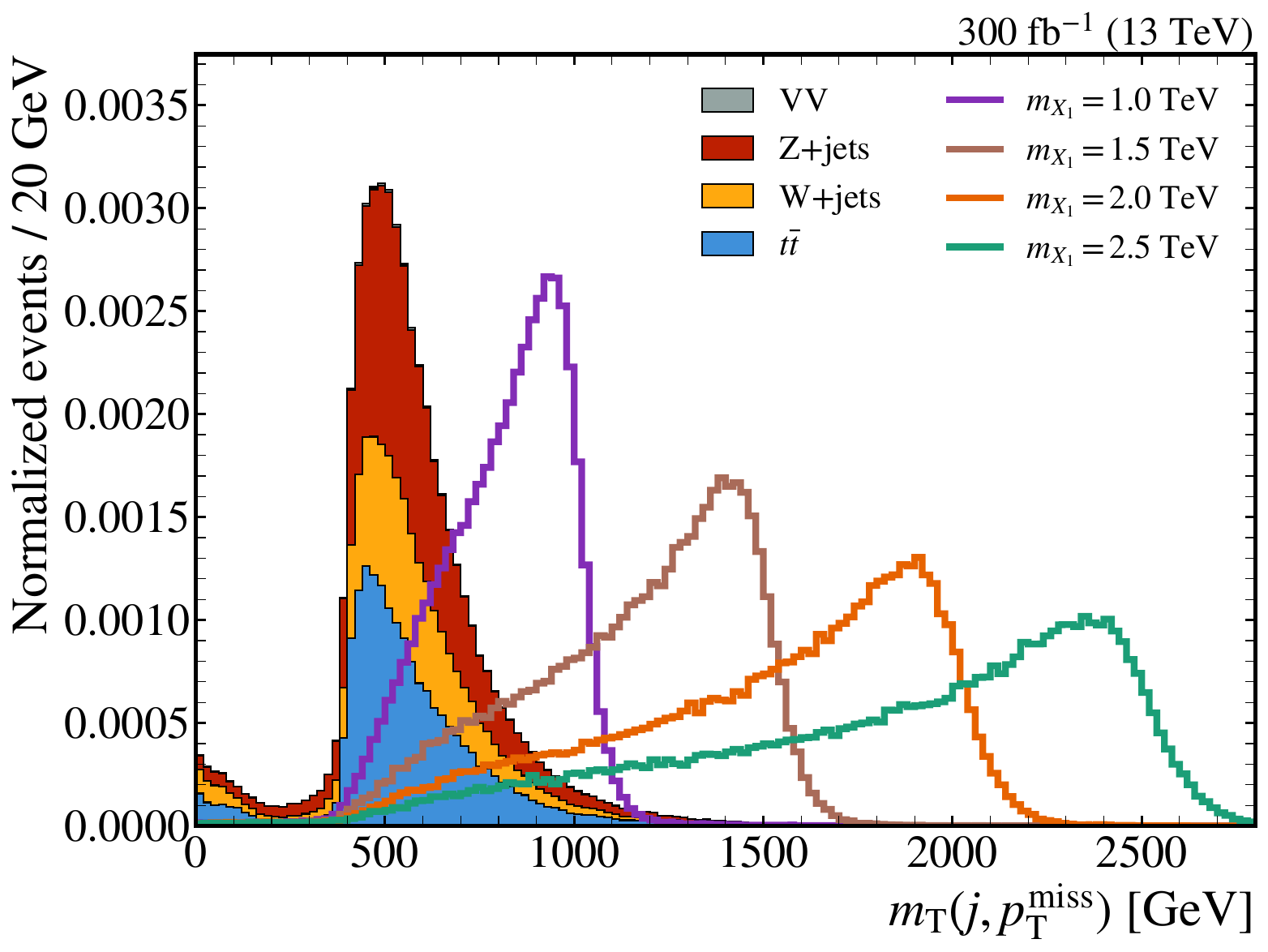}\\[3mm]		
    \caption{The transverse momentum ($p_\mathrm{T}$) distributions of the final-state objects are presented, along with the transverse mass ($m_\mathrm{T}$) between the light-flavor jet and the missing transverse momentum ($p_\mathrm{T}^{\text{miss}}$). For $j$ ($b$), the initial $p_\mathrm{T}$ bin is 150 (20)~GeV, while the $m_\mathrm{T}$ distribution starts from zero. All results are shown for signal samples with $\lambda_1 = 0.1$ and $\lambda_2 = 0.1$.}
	\label{fig:kinematics}%
\end{figure}

Some kinematic distributions illustrating the signal topology are shown in Fig.~\ref{fig:kinematics}. 
The leading jet $p_{\mathrm{T}}$ and $p_{\mathrm{T}}^{\mathrm{miss}}$ show a characteristic Jacobian-like peak near $p_\mathrm{T} \simeq m_{X_1}/2$, reflecting the two-body decay kinematics of the heavy mediator.
The associated $b$ jet most likely originates from gluon splitting and is therefore much softer than the light-flavor jet produced in the heavy mediator decay. Its kinematic properties are also largely insensitive to different $X_1$ mass scenarios. The transverse mass formed from the light-flavor jet and the missing transverse momentum, $m_\mathrm{T}(j,p_\mathrm{T}^{\mathrm{miss}})$, is particularly sensitive to the signal kinematics. For signal events, the two-body decay of the heavy mediator produces an endpoint near $m_{X_1}$, resulting in a much harder $m_\mathrm{T}$ spectrum than in the SM backgrounds. As $m_{X_1}$ increases, this endpoint shifts to higher values, enhancing the separation between signal and background. 

\subsection{BDT Analysis}
To improve the separation between signal and background, a boosted decision tree (BDT) classifier was trained using the Toolkit for Multivariate Data Analysis (TMVA) in ROOT~\cite{Voss:2009rK}. The BDT training was performed on a $3 \times 3$ grid of coupling values, with $\lambda_1,\lambda_2 \in \{0.1,0.3,0.5\}$, separately for each of the four $X_1$ mass points.

\begin{figure}
	\centering 
    \includegraphics[width=0.4\textwidth]{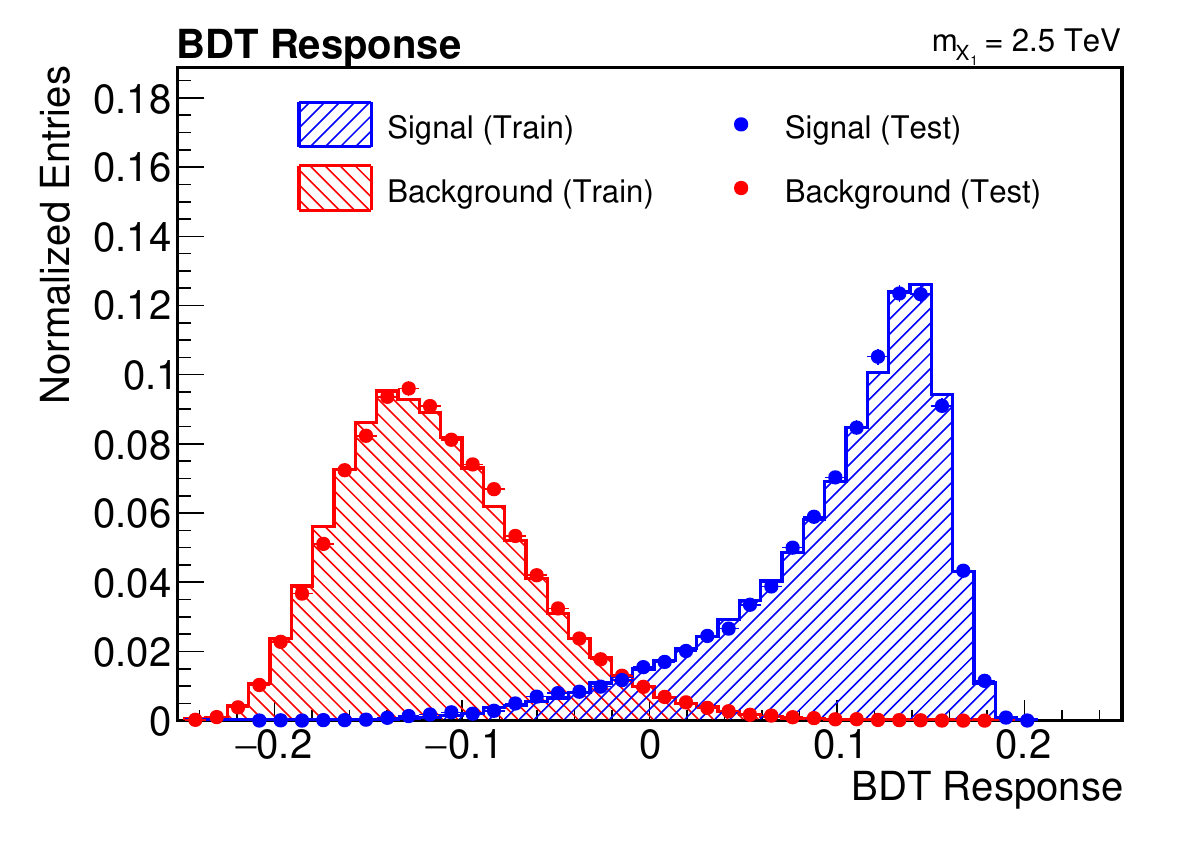}
    \caption{The BDT response to background and signal samples for $m_{X_1} = 2.5$~TeV. 
    }    
    \label{fig:bdt_response}%
\end{figure}

\begin{table}[t]
\centering
\begin{tabular}{cccc}
\hline\hline
$m_{X_1}$ [TeV] & AUC & Threshold & Significance \\
\hline
1.0 & 0.894 & 0.058 & 6.67 \\
1.5 & 0.957 & 0.095 & 2.41 \\
2.0 & 0.981 & 0.113 & 1.06 \\
2.5 & 0.989 & 0.123 & 0.44 \\
\hline\hline
\end{tabular}
\caption{BDT performance for each $m_{X_1}$ benchmark: area under the
receiver operating characteristic curve (AUC), optimized threshold on the
BDT score, and the corresponding signal significance.}
\label{tab:bdt}
\end{table}

Ten variables were used as input features for the training: $p_\mathrm{T}(j)$, $p_\mathrm{T}(b)$, $p_\mathrm{T}^{\mathrm{miss}}$, $\Delta{\phi(j,b)}$, $\Delta{R(j,b)}$, $\Delta{\phi(b,p_\mathrm{T}^{\mathrm{miss}})}$, $\Delta{\phi(j,p_\mathrm{T}^{\mathrm{miss}})}$, $\eta(j)$, $\eta(b)$ and $m_\mathrm{T}(j,p_\mathrm{T}^{\mathrm{miss}})$. 
Among them, the transverse mass $m_\mathrm{T}(j,p_\mathrm{T}^{\mathrm{miss}})$ has the highest discriminating power. 
Figure~\ref{fig:bdt_response} shows the BDT response for the training and test samples at $m_{X_1}=2.5~\mathrm{TeV}$.
Table~\ref{tab:bdt} lists the area under the receiver operating
characteristic curve (AUC) for each mass point. The AUC increases with
$m_{X_1}$, showing that BDTs trained on higher-$m_{X_1}$ signal samples
achieve better signal--background discrimination.
A selection is applied to the BDT output score, requiring the score to
exceed a threshold optimized to maximize the significance. The
optimized thresholds and the corresponding significances are also listed
in Table~\ref{tab:bdt}.

\section{Results}
\label{sec:results}

The statistical interpretation was performed using a modified frequentist approach based on the CL$_\mathrm{s}$ method~\cite{Read:2002hq}. Expected exclusion limits at the 95\% confidence level (CL) were evaluated using the asymptotic CL$_\mathrm{s}$~\cite{CMS-NOTE-2011-005} for a single-bin counting experiment after the BDT selection.

The likelihood function is defined as
\begin{equation}
    \mathcal{L}(n_{\mathrm{obs}} \mid n_s,n_b,\theta)
    =
    \mathrm{Pois}(n_{\mathrm{obs}} \mid n_s+n_b)
    \prod_i G(\theta_i),
\end{equation}
where $n_s$ and $n_b$ denote the expected signal and background yields, respectively, and each $\theta_i$ represents a nuisance parameter associated with statistical and systematic uncertainties. The Poisson term describes the single-bin counting model, while the Gaussian constraint terms $G(\theta_i)$ constrain the nuisance parameters. The expected limits are derived using the Asimov dataset under the background-only hypothesis. The statistical uncertainties associated with the simulated samples range from 
1.1\% to 3.7\%.

\begin{figure}[ht!]
	\centering 
    \includegraphics[width=0.4\textwidth]{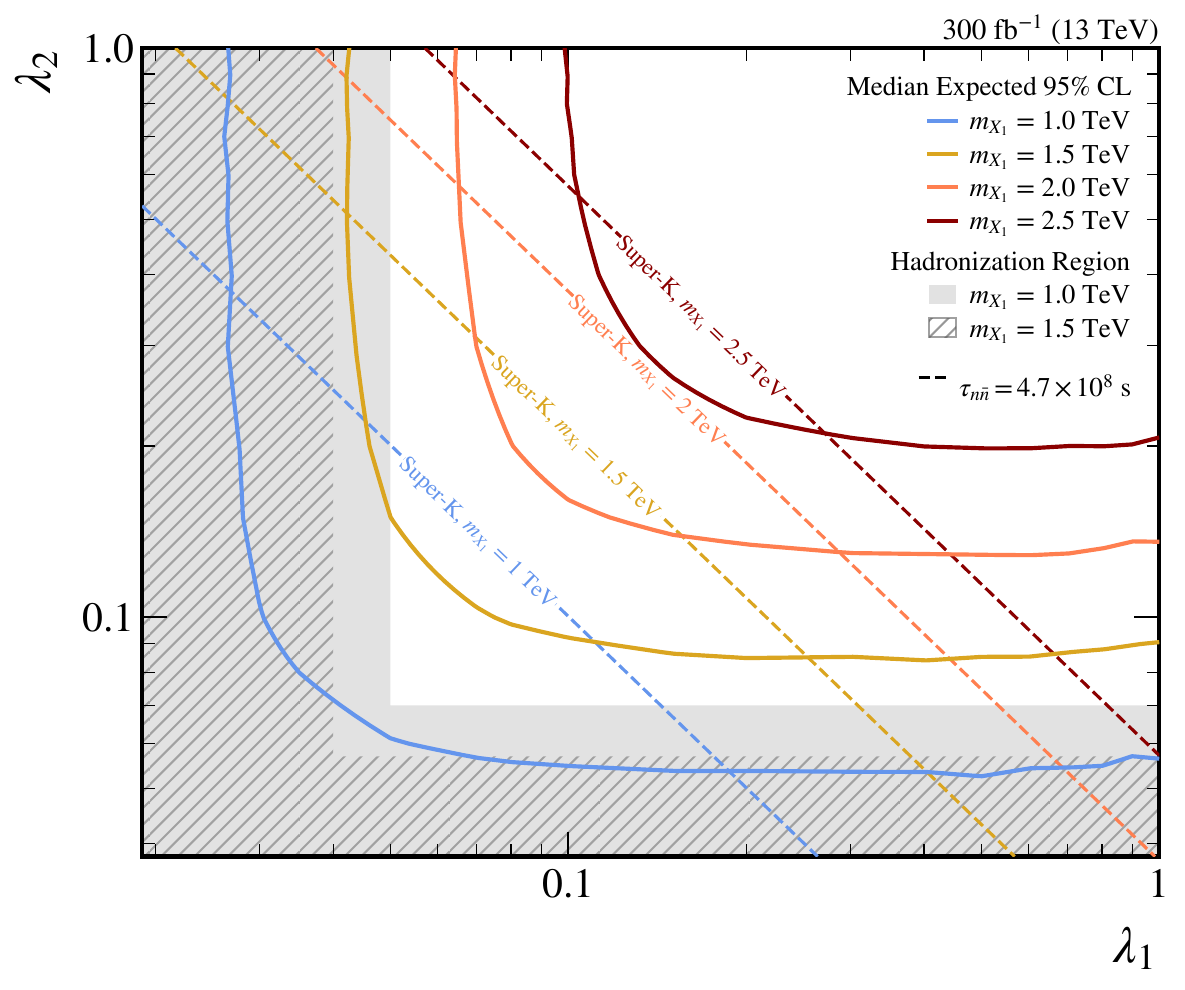}
    \includegraphics[width=0.4\textwidth]{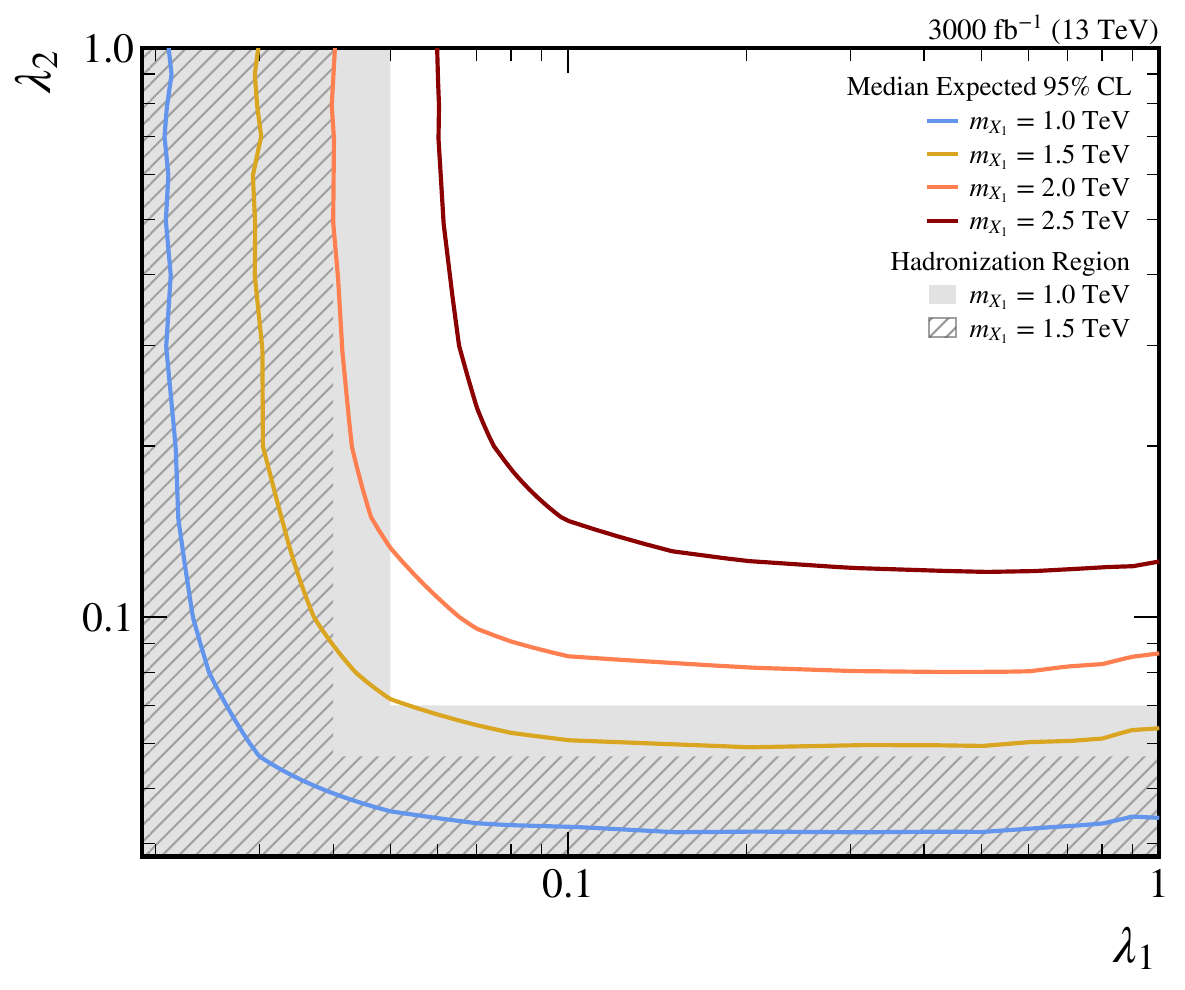}
    \caption{The projected limits on the coupling strength parameter space for 300~fb$^{-1}$ (top) and 3000~fb$^{-1}$ (bottom) are shown. 
    The solid lines correspond to the 95\% confidence level upper limit, with regions above and to the right of each contour excluded.
    The shaded regions indicate the non-perturbative hadronization region. 
    The dashed lines on the top panel show the constraints from the Super-Kamiokande limit on the $n$--$\bar{n}$ oscillation, with regions above and to the right of each line excluded.}
	\label{fig_limit}%
\end{figure}

Fig.~\ref{fig_limit} shows the median expected exclusion contours at the 95\% CL in the $(\lambda_1, \lambda_2)$ plane for the four benchmark $m_{X_1}$ values, assuming integrated luminosities of 300~fb$^{-1}$, corresponding to Run~3, and 3000~fb$^{-1}$, corresponding to the HL-LHC. 

The following limits are given in the mass order $m_{X_1} = 1.0$, 1.5, 2.0, and 2.5~TeV. Assuming an integrated luminosity of 300~fb$^{-1}$, values of $\lambda_2$ above approximately 0.05, 0.09, 0.13, and 0.20 
are excluded over most of the explored parameter space, while the corresponding limits on $\lambda_1$ are approximately 0.03, 0.04, 0.07, and 0.11. 
Assuming 3000~fb$^{-1}$, the limits improve to approximately 0.04, 0.06, 0.08, and 0.12 for $\lambda_2$, and 0.02, 0.03, 0.04, and 0.06 for $\lambda_1$.
The exclusion limits are weaker for larger $m_{X_1}$ because of the decreasing production cross section.

The shaded regions indicate parameter space where the \texttt{MadGraph5} cross section prediction becomes unreliable due to large non-perturbative effects at the hadronization scale, determined by the sizes of the $X_1$ partial widths. Of the four benchmark mass points considered, only the two for which the exclusion contour enters this non-perturbative region are shaded.

To assess the robustness of the exclusion limits, we also evaluate limits including the dominant systematic uncertainties. Following the CMS monojet analysis~\cite{PhysRevD.97.092005}, we assign a combined experimental normalization uncertainty of approximately 9\%, incorporating contributions from the jet energy scale and missing transverse momentum reconstruction. In addition, we include a 10\% uncertainty on the signal cross section, although its impact on the resulting limits is negligible. After including these systematic uncertainties, the upper limits on $\lambda_2$ are weakened by approximately 10\% at $m_{X_1} = 2.5$~TeV, and by up to a factor of two at $m_{X_1} = 1.0$~TeV, where the sensitivity becomes systematics-dominated.

The same model was studied by the CMS Collaboration ~\cite{PhysRevD.97.092005} in a different coupling scenario using 13~TeV data corresponding to an integrated luminosity of 35.9~fb$^{-1}$. 
In that analysis, events containing any $b$-tagged jets are vetoed, whereas the analysis presented here explicitly requires an associated $b$ jet, making this monojet search orthogonal to their event selection.
In addition, a complementary search strategy requiring an associated $b$ jet was proposed in Ref.~\cite{Kalsi:2024hfe}, targeting the leptonic decay of the top quark produced in $X \to t\psi$. 
Although the production mechanism is similar to that considered here, the different mediator decay mode leads to distinct branching ratios and event topologies.
This type of search would therefore provide a complementary and orthogonal probe of the ($\lambda_1, \lambda_2$) parameter space.

The couplings considered here can also contribute at the $\Delta B = 2$ level to $n$--$\bar{n}$ oscillations~\cite{Mohapatra:1980qe,Babu:2013yca}. They yield a lifetime $\tau_{n\bar{n}} \propto (\lambda_u^2 \lambda_{db}^2 / m_X^4)^{-1}$, which is structurally similar to the one computed in ref.~\cite{Dev:2015uca}, after formulating the lifetime in terms of our model setup in Eq.~\ref{eq:lag_int}~\cite{AllahverdiEtAl:PrivateCommunication}. The constraints from the Super-Kamiokande limit on the $n$--$\bar{n}$ oscillation lifetime, $\tau_{n\bar{n}} > 4.7\times10^{8}$ s at 90\% CL~\cite{Super-Kamiokande:2020bov}, are shown together with the monojet limits in Fig.~\ref{fig_limit}, for $m_\psi = 1$ GeV and $m_{X_2} \gg m_{X_1}$. These constraints complement the regions covered by the monojet sensitivity at higher scalar masses.

\begin{figure}
	\centering 
    \includegraphics[width=\columnwidth]{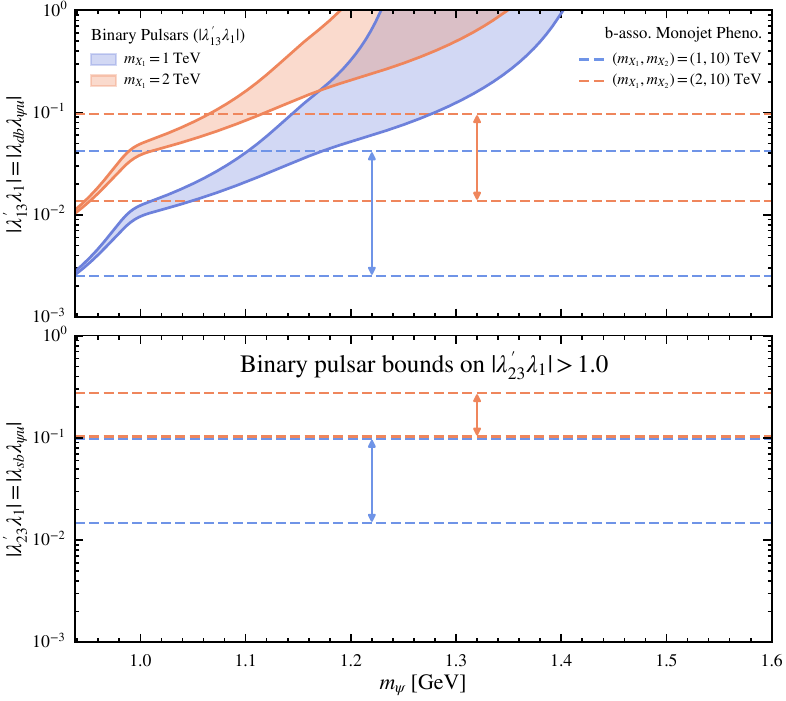}
 	\caption{Projected monojet upper limits on $|\lambda_1\lambda_2|$ for the $d$--$b$--$u$ (top) and $s$--$b$--$u$ (bottom) coupling combination, compared with the binary-pulsar bounds of Ref.~\cite{Allahverdi:2024ygd}, as a function of the Majorana fermion mass $m_\psi$ for $m_X = 1$ and $2$~TeV. The dashed horizontal lines indicate the range of monojet upper limits at $m_\psi = 1$~GeV for $300~\mathrm{fb}^{-1}$, which depends on the individual values of $\lambda_1$ and $\lambda_2$. The shaded bands show the $2\sigma$ binary-pulsar bounds for $m_X = 1$~TeV (blue) and $2$~TeV (orange), and their width reflects the uncertainty in the nucleonic and hyperonic EoS. Coupling products above the bands are excluded. For the $s$--$b$--$u$ combination, the binary-pulsar bounds lie above $|\lambda_1\lambda_2| \sim 1$ and are not shown. The left edge of the plot corresponds to $m_\psi = m_p - m_e \simeq 937.76$~MeV.}
	\label{fig_astrophysicalInterpretation}
\end{figure}

We find that the projected monojet sensitivities are complementary to astrophysical constraints derived from neutron stars~\cite{McKeen:2018xwc,McKeen:2020oyr,Berryman:2023rmh, Berryman:2022zic,Zakeri:2023xyj, Gardner:2023wyl,Allahverdi:2024ygd}.
Fig.~\ref{fig_astrophysicalInterpretation} compares the projected monojet limits on the $d$--$b$--$u$ coupling combinations with the binary-pulsar bounds of Ref.~\cite{Allahverdi:2024ygd}. For this flavor combination, neutron and hyperon decays in the pulsars ($n \to \psi \gamma$, kinematically allowed up to $m_\psi \sim 1.4$~GeV from in-medium baryon Fermi energy) impose an upper limit of $|\lambda_1\lambda_2| \sim 10^{-2}$ for $m_\psi \sim 1$~GeV and $m_X=1$~TeV. 
The width of the pulsar bands reflects the uncertainty in the nucleonic/hyperonic equation of state (EoS). Depending on the individual values of $\lambda_1$ and $\lambda_2$, our projected monojet searches exclude $|\lambda_1\lambda_2|$ down to values between $0.002$ and $0.056$ at $300~\mathrm{fb}^{-1}$ and between $0.002$ and $0.044$ at $3000~\mathrm{fb}^{-1}$. 
For slightly larger masses, $m_\psi \gtrsim 1.4$~GeV, however, the decays become kinematically suppressed, weakening the astrophysical upper limits; in this regime, monojet searches can provide the most stringent upper limits without degradation at larger $m_\psi$. 
For other flavor combinations, such as $s$--$b$--$u$, the baryon decays are sufficiently CKM-suppressed that they do not yield competitive limits compared to collider searches, as shown in the lower plot of Fig.~\ref{fig_astrophysicalInterpretation}.


\section{Summary and Conclusion}
\label{sec:summary}
We have presented a search strategy for a DM candidate in a $b$-associated monojet final state, which can be tested experimentally at the LHC.
The DM candidate is a Majorana fermion that couples to up quarks through the heavy scalar mediator $X$, which is produced through the fusion of two down-type quarks. Since the $ds$ coupling is strongly constrained by dinucleon decay searches, we focus on the $db$ and $sb$ couplings, for which the initial-state $b$ quark from gluon splitting yields an additional $b$ jet. A standard object and event selection is combined with BDT classifiers to enhance the separation between signal and SM background processes.

We derive projected 95\% CL upper limits on the couplings for $m_{X_1} = 1.0$, 1.5, 2.0, and 2.5 TeV, considering both the Run 3 and HL-LHC scenarios. 
Compared with the previous CMS monojet analysis, in which the $ds$ coupling was allowed and events with $b$-tagged jets were vetoed, the present study probes a complementary region of the parameter space. 
The $X \rightarrow t\psi$ channel of Ref.~\cite{Kalsi:2024hfe} shares the $b$-associated production through the $db$ and $sb$ couplings, but involves the $t\psi$ decay coupling instead of $\lambda_{\psi u}$, giving independent sensitivity to the same production couplings.
We also compare the projected limits with the constraints from Super-Kamiokande and binary pulsars. In most of the parameter space, the projected monojet sensitivity exceeds the current Super-Kamiokande constraints on $n$--$\bar{n}$ oscillations. For the $d$--$b$--$u$ coupling combination, it is comparable to the binary-pulsar bounds at $m_\psi = 1$~GeV. 
These results show the potential of $b$-associated monojet searches at the LHC to probe baryon-number-violating interactions and dark matter, as a complement to laboratory and astrophysical constraints.

\section*{Acknowledgements}
U.J., S.K. and J.L. are supported by the National Research Foundation of Korea (NRF) grant No. 2023R1A2C2002751. J.L. is also supported by the Yonsei Fellowship, funded by Lee Youn Jae and by the Yonsei University Research Fund of 2026-22-0257.
A.C. and T.K. are supported in part by the US Department of Energy grant DE-SC0010813. 
The work of I.W. is supported by the Basic Science Research Program through the National Research Foundation of Korea (NRF) funded by the Ministry of Education (2018R1A6A1A06024977).
D.R. gratefully acknowledges support from Vanderbilt University and the U.S. National Science Foundation. The work of D.R. is supported in part by NSF Award PHY-2411502.
The work of A.T. is supported in part by the U.S. DOE grant DE-SC0010143. 
This manuscript has been authored by Fermi Forward Discovery Group, LLC under Contract No. 89243024CSC000002 with the U.S. Department of Energy, Office of Science, Office of High Energy Physics. 

\bibliographystyle{elsarticle-num-names} 
\bibliography{bibo}






\end{document}